%% file: main.tex
\documentclass[sigconf, screen]{acmart}

\setcopyright{none}
\acmYear{2027}
\acmISBN{978-x-xxxx-xxxx-x/YY/MM}
\acmDOI{XXXXXXX.XXXXXXX}
\input{preamble}
\input{macros}

\input{results/numbers}      

\begin{document}

\title{\name{}: Taming PCIe Contention Collapse via Time-Shared Link Scheduling for LLM Serving}

\author{Desen Sun}
\affiliation{%
  \institution{University of Waterloo}
  \city{Waterloo}
  \country{Canada}
}
\email{desen.sun@uwaterloo.ca}

\author{Sihang Liu}
\affiliation{%
  \institution{University of Waterloo}
  \city{Waterloo}
  \country{Canada}
}
\email{sihangliu@uwaterloo.ca}

\input{sec/0_abs}

\maketitle

\input{sec/1_intro}
\input{sec/2_back}
\input{sec/3_motiv}
\input{sec/4_idea}
\input{sec/4_design}
\input{sec/5_impl}
\input{sec/6_eval}
\input{sec/7_relat}
\input{sec/8_con}


\bibliographystyle{ACM-Reference-Format}
\bibliography{bib/ml, bib/sys, bib/misc}

\end{document}

%% file: preamble.tex
\usepackage{subcaption}
\usepackage{amsmath}
\usepackage{xspace}
\usepackage{multicol}
\usepackage{multirow}
\usepackage{booktabs}
\usepackage{cleveref}
\usepackage[super]{nth}
\usepackage{enumitem}
\usepackage{amsmath}
\usepackage{svg}
\usepackage[normalem]{ulem}

\usepackage{siunitx}
\DeclareSIUnit\dollar{\$}
\DeclareSIUnit{\month}{month}
\DeclareSIUnit{\thousand}{k}
\DeclareSIUnit{\million}{M}

\usepackage{makecell}

\usepackage{array}\usepackage{algorithm}
\usepackage{algpseudocode}

\usepackage{tcolorbox}
\newtcolorbox[auto counter, crefname={observation}{observations}, Crefname={Observation}{Observations}]{observation}[1][]{
  colback=black!4, colframe=black!60, boxrule=0.5pt, arc=1.5pt,
  left=4pt, right=4pt, top=3pt, bottom=3pt, boxsep=0pt,
  before skip=6pt plus 2pt, after skip=6pt plus 2pt,
  before upper={\textbf{Observation~\thetcbcounter.}\ },
  #1
}

\crefname{algorithm}{algorithm}{algorithms}
\Crefname{algorithm}{Algorithm}{Algorithms}

\makeatletter
\renewcommand{\@parfont}{\bfseries}
\makeatother

%% file: macros.tex
\newcommand{\name}{CoordFlow\xspace}
\newcommand{\eg}{e.g.,\xspace}

\newcommand{\updated}[1]{\textcolor{black}{#1}}

%% file: results/numbers.tex
\newcommand{\linkHtoDAda}{24.4}  
\newcommand{\linkRingAda}{24.8}  
\newcommand{\mixHtoDAda}{1.6}  
\newcommand{\mixSumAda}{18.6}  
\newcommand{\linesVllmK}{3.6}  
\newcommand{\linesSglangK}{1.9}  

%% file: sec/0_abs.tex
\begin{abstract}
Serving large language models (LLMs) on commodity PCIe-connected GPUs simultaneously contains device-to-device (D2D) collectives for parallel execution and host--device copies for offloaded model weights and key-value (KV) caches. Existing serving stacks issue these data flows independently, implicitly assuming that PCIe bandwidth could be divided additively under concurrency. Our characterization across two topology multi-GPU servers falsifies this assumption: when concurrent transfers contend on shared PCIe paths, the bandwidth division is biased and may even lead to the degradation of the aggregate bandwidth. We call this phenomenon as \emph{contention collapse}. 

We present \name{}, a scheduler that manages each GPU's PCIe link as a time-shared, exclusively allocated resource at \emph{chunk} granularity. \name{} enforces \emph{PCIe Time-Sharing} through conflict-free D2D round decomposition and an online cross-flow exclusion gate against host--device copies. To eliminate the latency penalties of exclusive access, \name{} introduces \emph{Priority-Aware Preemptible Scheduling}, which prioritizes D2D collectives while preempting background host copies, and \emph{Zero-Idle PCIe Pipelining}, which overlaps per-round dispatch, computation, and combine on GPUs. Integrated into vLLM and SGLang across three representative PCIe-connected servers and four LLM workloads, \name{} accelerates Time-to-First-Token by $1.11-2.16\times$ and Time-between-Token by up to $1.12-1.48\times$ over vLLM and SGLang.
\end{abstract}

%% file: sec/1_intro.tex
\section{Introduction}
\label{sec:intro}


Commodity multi-GPU servers interconnected via PCIe form a primary deployment platform for large language model (LLM) inference \cite{ecoserve,fei2026variopathworkloadawarealltoallcommunication,lee2026efficientexpertparallelcommunicationpcieconnected}. Serving engines usually combine multi-GPU parallelism~\cite{Director,lee2026efficientexpertparallelcommunicationpcieconnected,fei2026variopathworkloadawarealltoallcommunication,chen2026zeppacceleratingdistributedmoe} with host-memory offloading of inactive expert weights and key-value (KV) caches~\cite{liu2026fluxmoedecouplingexpertresidency,Strata,PowerInfer}. Together, parallel execution and state offloading drive two concurrent classes of data flows across every GPU's PCIe link: latency-critical device-to-device (D2D) collectives and bandwidth-intensive host-to-device (H2D) or device-to-host (D2H) copies.

\updated{Prior work has developed dedicated support for each class of flows. For offloading, serving engines keep the KV caches of inactive sessions or reused contexts~\cite{vllm,CachedAttention,CacheBlend} and inactive Mixture-of-Experts (MoE) experts~\cite{patterns_behind_chaos,finemoe} in host memory and reload them on demand, often on separate streams that overlap with execution, as in FluxMoE~\cite{liu2026fluxmoedecouplingexpertresidency} and Strata~\cite{Strata}.
For parallel execution, tensor parallelism (TP)~\cite{shoeybi2020megatronlmtrainingmultibillionparameter,gond2026tokenweave}, expert parallelism (EP)~\cite{chen2026zeppacceleratingdistributedmoe}, and the EP load balancer (EPLB)~\cite{Director,LAER-MoE,zhang2026taottopologyawareoptimaltransport} rely on All-Reduce and All-to-All (A2A) collectives from libraries such as the NVIDIA Collective Communications Library (NCCL)~\cite{nccl} and DeepEP~\cite{deepep2025}. Recent PCIe-aware frameworks further tailor A2A exchanges through round-based path scheduling (VarioPath~\cite{fei2026variopathworkloadawarealltoallcommunication}) and host-memory relaying (ThunderEP~\cite{lee2026efficientexpertparallelcommunicationpcieconnected}).}

\updated{However, existing support has two key limitations. (1) \emph{Unrestricted concurrency within a collective:} libraries such as NCCL launch the transfers to all peers concurrently, assuming dedicated, contention-free links. (2) \emph{Independent scheduling across flows:} offloaders issue host--device copies regardless of the collectives active on the same links, and even the PCIe-aware frameworks optimize A2A exchanges in isolation, leaving cross-flow interference within a server unaddressed.}
\updated{Both limitations stem from the same unexamined architectural assumption:} \emph{the PCIe interconnect behaves as a statistically multiplexed pipe whose bandwidth divides additively among concurrent transfers.}

Our characterization across host-bridge-connected (\texttt{NODE}) and switch-connected (\texttt{PIX}/\texttt{PXB}) PCIe servers (\Cref{sec:back:pcie,sec:motiv}) contradicts this assumption \updated{in both cases. Within a collective, a multi-peer A2A exchange on \texttt{NODE} topologies loses most of the throughput achieved by sequential single-peer rounds when all GPU pairs transmit simultaneously (\Cref{sec:motiv:a2a}). Across flows,} on a four-GPU \texttt{NODE} server, the standalone H2D copies and a D2D peer ring sustain \linkHtoDAda{} and \linkRingAda{}\,GB/s per GPU link, respectively, but executing both flows concurrently drops their combined throughput to \mixSumAda{}\,GB/s while starving H2D to \mixHtoDAda{}\,GB/s \updated{(\Cref{sec:motiv:mix})}. 
Our experiment with varying peer transfer rates further reveals that aggregate throughput declines linearly as concurrent peer traffic rises, confirming destructive contention across shared link paths. We term this non-additive loss of aggregate bandwidth \emph{contention collapse}. \updated{The first challenge is therefore to \emph{avoid contention collapse}, which requires exclusive access to shared PCIe paths: conflicting transfers take turns on a path instead of running concurrently.}

\updated{However, enabling exclusive PCIe access raises a second challenge: \emph{eliminating concurrency alone may not reduce end-to-end latency}.}
Streaming offloaders that overlap host copies with collectives trigger contention collapse, whereas synchronous offloaders that stall collectives until the host copies complete introduce severe head-of-line blocking on the critical path. Moreover, serializing an A2A exchange into conflict-free rounds may induce barrier-synchronized rounds that leave PCIe ports idle during kernel execution. 
Therefore, efficient PCIe management requires coordinating conflicting transfers while accounting for both critical-path urgency and fine-grained computation dependencies.

To overcome both challenges, serving systems should manage each PCIe link as a \emph{time-shared, exclusively allocated resource}. In this abstraction, directional GPU ports serve as single-issue resources. We model critical collectives and background transfers as schedulable tasks grouped by temporal slack, using an adaptive \emph{chunk} as the basic scheduling granularity. 
By splitting transfers into chunks, the runtime scheduler can enforce conflict-free port access and preempt background transfers at chunk boundaries despite non-preemptive hardware. This design also pipelines fine-grained dataflow between PCIe links and GPU compute engines.

Guided by this abstraction, we design and implement \name{}, an offline--online PCIe data-flow scheduler.
First, \updated{to avoid contention collapse,} \name{} enforces \emph{PCIe Time-Sharing} (\Cref{sec:design:abs}) by decomposing D2D traffic matrices into conflict-free port-matching rounds and gating asynchronous background copies against active collectives. 
Second, \name{} eliminates the head-of-line blocking and barrier bubbles of exclusive access (\Cref{sec:design:gaps}) through two chunk-level mechanisms. (1) \emph{Priority-Aware Preemptible Scheduling} prioritizes zero-slack D2D collectives while fitting adaptive background chunks into profiled inter-collective intervals. (2) \emph{Zero-Idle PCIe Pipelining} overlaps per-round dispatch, computation, and combine on dedicated GPU copy engines while backfilling free port intervals with ready chunks. 

We integrate \name{} into vLLM \cite{vllm} and SGLang \cite{zheng2024sglangefficientexecutionstructured} (\Cref{sec:impl}) and evaluate four LLM serving scenarios across three PCIe-connected servers that follow \texttt{NODE} and \texttt{PIX}/\texttt{PXB} topologies (\Cref{sec:eval}): Expert Offloading, KV-Cache Offloading, Expert Parallelism Load Balancer (EPLB), and DP+EP MoE Exchange. On \texttt{NODE} servers where contention collapse is severe, \name{} improves Time-to-First-Token (TTFT) by up to $2.19\times$ and Time-between-Token (TBT) by $1.48\times$ over state-of-the-art systems. 
On switched \texttt{PIX}/\texttt{PXB} servers, \name{} preserves competitive offloading throughput while avoiding the shared host-uplink bottlenecks.

This paper makes the following contributions:
\begin{itemize}[leftmargin=*,itemsep=1pt,topsep=2pt]
\item  We characterize intra-collective and cross-flow PCIe \emph{contention collapse} across \texttt{NODE} and \texttt{PIX}/\texttt{PXB} topologies, showing how concurrent transfers degrade aggregate throughput and induce directional starvation (\Cref{sec:motiv}).
\item We formulate PCIe link management as chunk-granular time-shared scheduling over directional GPU ports, unifying port isolation, bounded-delay priority preemption, and work-conserving compute--communication pipelining (\Cref{sec:idea}).
\item  We conduct thorough evaluation across three PCIe~connected servers and four LLM workloads against framework runtimes and recent systems (\Cref{sec:eval}).
\end{itemize}

%% file: sec/2_back.tex
\section{Background}
\label{sec:back}

\subsection{LLM Serving and Host--Device Offloading}
\label{sec:back:models}
Modern foundation models scale \updated{from tens of billions to trillion} parameters across dense and sparse MoE architectures~\cite{deepseekai2026deepseekv4,glm5team2026glm5vibecodingagentic,kimiteam2026kimik3openfrontier,qwen,museglimmerteam2026museglimmer30b}. Serving an LLM request consists of a compute-bound prefill phase over the input prompt followed by a memory-bound decode phase generating one token per step. When model parameters and active request states exceed GPU memory capacity, serving systems combine multi-GPU parallel execution~\cite{Director,lee2026efficientexpertparallelcommunicationpcieconnected,fei2026variopathworkloadawarealltoallcommunication} (\Cref{sec:back:parallel}) with host-memory offloading~\cite{liu2026fluxmoedecouplingexpertresidency,Strata,CacheBlend,CachedAttention,patterns_behind_chaos,finemoe}, generating concurrent D2D, H2D, and D2H flows over PCIe.

Offloading introduces two distinct host--device traffic patterns. First, \updated{serving engines move the \emph{KV cache} of inactive sessions, preempted requests, or reusable contexts to host DRAM via D2H copies, and reload it via H2D copies when it is needed again}~\cite{Strata,vllm,CachedAttention,CacheBlend}. This reloading operation injects large H2D bursts \updated{in} long-context scenarios. Second, weight-offloading systems store cold model \emph{weights} in host DRAM to free GPU memory for larger batches. \updated{They stream} weights back via H2D copies ahead of layer execution. MoE offloaders, for instance, store inactive experts in host DRAM and prefetch required experts layer by layer~\cite{liu2026fluxmoedecouplingexpertresidency,patterns_behind_chaos,finemoe}, generating \updated{H2D traffic during a forward pass whenever a required expert is not resident on the GPU}.

\label{sec:back:parallel}
While offloading expands effective memory capacity, further reducing request latency requires the capability of multiple GPUs to distribute computation. TP~\cite{shoeybi2020megatronlmtrainingmultibillionparameter,gond2026tokenweave} partitions layer weights across GPUs and executes D2D All-Reduce collectives twice per transformer layer. 
\updated{For MoE models, EP~\cite{lee2026efficientexpertparallelcommunicationpcieconnected,fei2026variopathworkloadawarealltoallcommunication} distributes experts across GPUs. Each MoE layer uses D2D A2A collectives to dispatch token activations to the selected experts and return their outputs.}
Because expert popularity exhibits dynamic skew across requests, EP \updated{systems} also run online EPLB~\cite{Director,LAER-MoE,zhang2026taottopologyawareoptimaltransport}, periodically redistributing \updated{several gigabytes of} expert weights across GPUs via D2D transfers and compounding inter-GPU communications.

\subsection{PCIe Interconnect}
\label{sec:back:pcie}
\begin{figure}[t]
\centering
\includegraphics[width=\columnwidth]{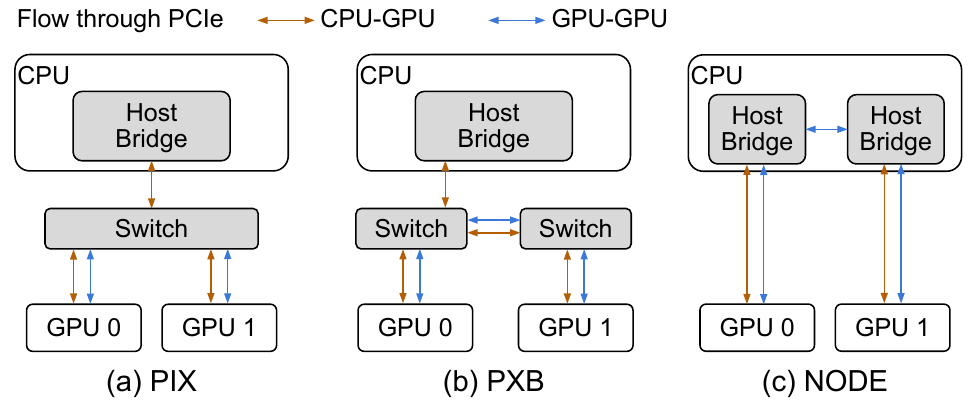}
\caption{Data paths in the \texttt{PIX}, \texttt{PXB}, and \texttt{NODE} topologies.  
}
\label{fig:pcie-flows}
\end{figure}

Each GPU connects to the \updated{PCIe fabric via a bidirectional} \emph{link}\updated{; we call its two directions the GPU's inbound and outbound \emph{ports}, $\mathit{in}$ and $\mathit{out}$}. \updated{At the Transaction Layer Packet (TLP) level, writes are one-way: D2D peer writes and D2H writes leave the sender's $\mathit{out}$ as posted Write TLPs, and peer writes arrive on the receiver's $\mathit{in}$. An H2D DMA read, in contrast, is a split transaction that engages both directions of the link: the GPU issues non-posted Read Request TLPs on $\mathit{out}$ and receives the data in Completion TLPs on $\mathit{in}$.}
\updated{Beyond a GPU's own link, which paths these flows share depends on how the GPUs are wired to the host and to each other. \texttt{nvidia-smi} reports this connection type for each pair of GPUs.
We focus on three types common in commodity multi-GPU servers,} \texttt{PIX}, \texttt{PXB}, and \texttt{NODE} (\Cref{fig:pcie-flows})\updated{, and refer to them as PCIe topologies}.

\textbf{PIX} connects GPUs through a single shared PCIe switch (\Cref{fig:pcie-flows}(a)). Peer-to-Peer (P2P) D2D transfers route directly across switch ports without traversing the CPU host bridge, isolating D2D traffic from the host copies. Concurrent H2D or D2H copies across GPUs, however, share the switch's upstream link to the host bridge, dividing per-GPU host bandwidth, while D2D and host--device flows targeting the same GPU still contend on its local link ports.

\textbf{PXB} connects GPUs across multiple cascaded PCIe switches beneath a shared upstream switch without crossing the CPU host bridge (\Cref{fig:pcie-flows}(b)). Like \texttt{PIX}, \texttt{PXB} routes D2D traffic within the switch hierarchy while multiplexing concurrent host--device copies across shared upstream switch links\updated{; D2D transfers between GPUs under different switches additionally share these upstream links with host--device copies}. Production servers frequently combine \texttt{PIX} and \texttt{PXB} by attaching GPU pairs beneath leaf switches connected to a root switch.

\textbf{NODE} connects GPUs to separate PCIe host bridges within the same non-uniform memory access (NUMA) node (\Cref{fig:pcie-flows}(c)). \updated{Separate host bridges} provide independent host paths without an external switch-uplink bottleneck. Every D2D transfer, however, traverses the CPU's internal interconnect across host bridges, causing concurrent D2D and host--device flows to contend for shared resources within the host I/O subsystem (\Cref{sec:motiv:mix}).

%% file: sec/3_motiv.tex
\section{Motivation and Characterization}
\label{sec:motiv}

We characterize GPU PCIe systems across different topologies, focusing on contention within collectives (\Cref{sec:motiv:a2a}) and between host--device and D2D transfers (\Cref{sec:motiv:mix}).


\subsection{Contention in All-to-All Collectives}
\label{sec:motiv:a2a}

\begin{figure}[t]
\centering
\includegraphics[width=\columnwidth]{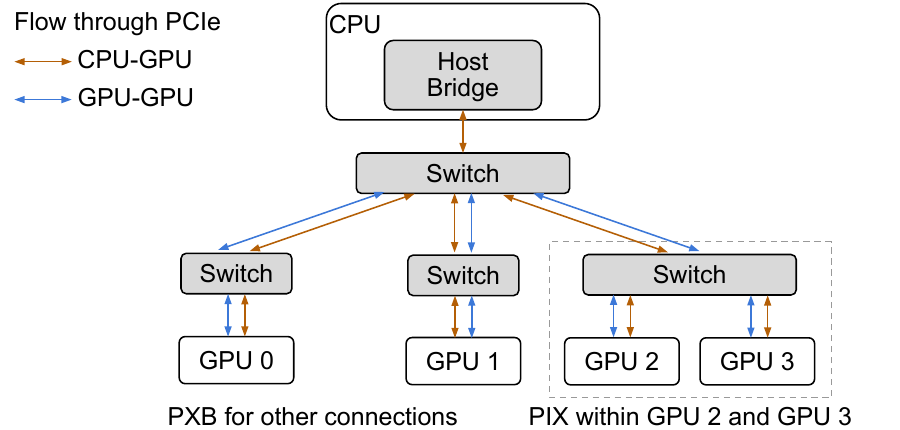}
\caption{Data paths in the \texttt{PIX}/\texttt{PXB} combined topologies. }
\label{fig:pcie-flows-pix+pxb}
\end{figure}

\begin{figure}[t]
\centering
\includegraphics[width=\linewidth]{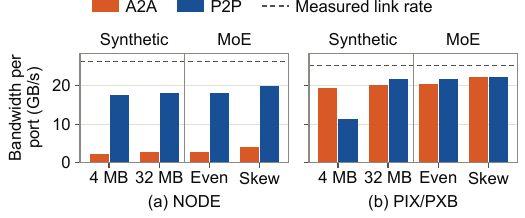}
\caption{All-to-all and multi-round P2P per-port bandwidth across \texttt{NODE} and \texttt{PIX}/\texttt{PXB} topologies.}
\label{fig:motiv-a2a}
\end{figure}

All-to-all (A2A) collectives are widely used for token routing in expert parallelism (EP) and weight redistribution in expert-parallel load balancing (EPLB), frequently executing alongside tensor-parallel (TP) collectives during LLM serving. To examine how PCIe topologies respond to multi-peer concurrency, we evaluate two four-GPU PCIe~4.0 configurations: one with host-bridge \texttt{NODE} connections (\Cref{fig:pcie-flows}(c)) and one with switched \texttt{PIX}/\texttt{PXB} connections (\Cref{fig:pcie-flows-pix+pxb}). Across uniform message sizes and both balanced and skewed MoE routing distributions, we \updated{use NCCL~\cite{nccl} to} compare naive concurrent A2A, where all GPU pairs transmit simultaneously, against a three-round sequential P2P schedule, where each GPU sends to and receives from one peer per round. We measure aggregate inbound bandwidth per GPU port to compare the efficiency of the two communication routes.
As shown in \Cref{fig:motiv-a2a}, the two topologies behave sharply differently under concurrent multi-peer traffic. On the \texttt{NODE} topology, naive A2A suffers severe contention collapse, achieving only a small fraction of the aggregate link bandwidth. In contrast, three-round sequential P2P over the same data volume maintains high throughput. \updated{A likely cause is that} simultaneous multi-peer transfers contend between host bridges, collapsing aggregate throughput instead of sharing it proportionally.
Conversely, the \texttt{PIX}/\texttt{PXB} topology sustains \updated{near-link-rate} throughput under both concurrent A2A and sequential P2P. The \updated{lower P2P bandwidth under small messages} comes from fixed start overhead. Its PCIe switch fabric routes D2D traffic directly between switches, bypassing the host I/O interconnect altogether.
\begin{observation}[label=tk:sources]
Unrestricted multi-peer concurrency collapses aggregate A2A bandwidth on \texttt{NODE} topologies, whereas switched \texttt{PIX}/\texttt{PXB} fabrics sustain stable D2D throughput without crossing the host bridge.
\end{observation}

\subsection{Cross-Flow Contention and Bandwidth Asymmetry}
\label{sec:motiv:mix}

\begin{figure}[t]
\centering
\includegraphics[width=\linewidth]{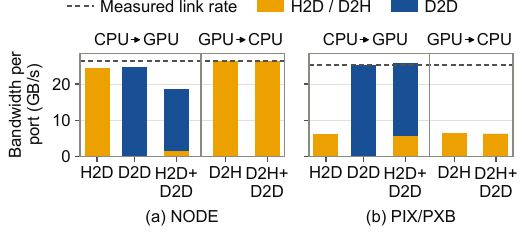}
\caption{Per-port bandwidth allocation with and without cross-flow contention in \texttt{NODE} and \texttt{PIX}/\texttt{PXB}. For GPU$\rightarrow$CPU, D2D happens after D2H, so its bandwidth is not included. }
\label{fig:motiv-link}
\end{figure}

High-throughput H2D and D2H copies are critical for hiding KV-cache reload and weight prefetch latency in offloaded serving, yet distributed execution runs these host--device copies concurrently with D2D collectives on the same GPU links. We evaluate three transfer patterns: H2D, D2D (implemented as a four-GPU P2P ring), and D2H. We first measure each pattern in isolation and then execute them concurrently across all four GPUs (\Cref{fig:motiv-link}).

On the \texttt{NODE} topology, all three transfer types approach the single-flow link cap in isolation, yet concurrent execution triggers both contention collapse and acute directional starvation. When H2D and D2D run simultaneously, H2D receives only a tiny fraction of link capacity. Moreover, combined H2D+D2D throughput drops below that of either isolated flow, directly stalling prefix reloads and GPU collectives. Asymmetry becomes even starker under concurrent D2H and D2D traffic (\eg KV-cache eviction alongside collectives), where \updated{D2H is effectively prioritized and takes up the whole link, so D2D makes no progress} until D2H finishes. The \texttt{PIX}/\texttt{PXB} topology \updated{shows the same starvation of D2D under D2H, whereas H2D and D2D coexist there without aggregate loss}; in addition, sharing a limited number of upstream host root ports caps standalone all-GPU H2D and D2H throughput at roughly 1/4 of the per-GPU link rate.
\begin{figure}[t]
\centering
\includegraphics{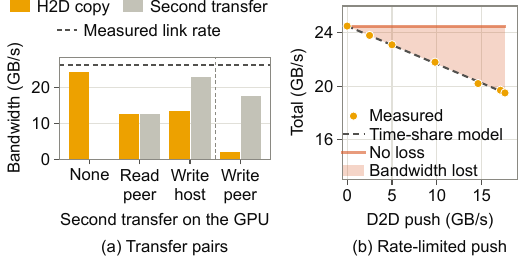}
\caption{Concurrent transfers on one GPU's link (\texttt{NODE}). (a) H2D bandwidth under a second concurrent transfer. 
(b) Aggregate bandwidth of an H2D copy and variable-rate D2D push vs.\ the time-share model.}

\label{fig:motiv-cause}
\end{figure}

To isolate the traffic combinations that cause collapse, \Cref{fig:motiv-cause}\updated{(a)} fixes an H2D flow into GPU~0 on the \texttt{NODE} topology while varying a second concurrent transfer on GPU~0: pulling data from a peer GPU (\texttt{read peer}), writing data to host DRAM (\texttt{write host}), or pushing data to a peer GPU (\texttt{write peer}). When GPU~0 concurrently receives data from both the host and a peer GPU, the two inbound flows divide the inbound port capacity cleanly with no loss in aggregate throughput. Concurrent H2D and D2H flows across opposite directions also retain high aggregate bandwidth. Contention collapse strikes specifically when GPU~0 receives H2D data while transmitting \updated{D2D data} outbound: H2D collapses and D2D degrades simultaneously, pulling combined throughput below standalone H2D. \updated{One possible reason is that D2D data crosses host bridges more slowly than the GPU sends it, stalling the outbound read requests that H2D depends on.}

\Cref{fig:motiv-cause}\updated{(b)} further quantifies this behavior by pairing an H2D copy with a rate-paced D2D push. As the D2D push rate rises, total link bandwidth \updated{falls linearly, moving steadily away from the flat no-loss line.} Increased concurrency therefore reduces total achievable PCIe throughput instead of merely redistributing fixed link capacity, motivating explicit time-shared link coordination.

\begin{observation}[label=tk:hostpeer]
Concurrent host--device and D2D flows trigger aggregate contention collapse and severe directional starvation, following an implicit, lossy time-sharing curve.
\end{observation}

%% file: sec/4_idea.tex
\section{\name{} Overview}
\label{sec:idea}

\subsection{Design Challenges and Principles}
\label{sec:idea:peer}

To eliminate the contention collapse identified in \Cref{tk:sources,tk:hostpeer} without stalling inference, \name{} manages each GPU's PCIe link as a \emph{time-shared, exclusively allocated resource}, analogous to a processor core, scheduled at \emph{chunk} granularity.
We first present the design principles of \name{} for preventing contention-induced bandwidth collapse. We then examine two key challenges that arise when implementing a system based on these principles.

\textbf{Design Principle: Eliminating Contention Collapse via PCIe Time-Sharing.}
Uncoordinated concurrency allows A2A collective (\Cref{tk:sources}) and asynchronous host--device offloads (\Cref{tk:hostpeer}) to contend simultaneously on shared PCIe paths, collapsing aggregate bandwidth. Overcoming contention collapse requires \emph{PCIe Time-Sharing}: treating directional GPU ports as exclusive resources so that at most one peer transfer occupies each port per collective round.

\begin{figure}[t]
    \centering
    \includegraphics[width=\linewidth]{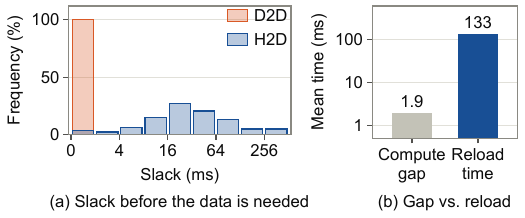}
    \caption{Transfer slack in KV-offloaded serving. (a) Slack from a transfer's completion to its use, for D2D and H2D. (b) Mean compute gap vs. KV reload time.}
    \label{fig:motiv_prio}
\end{figure}

\textbf{Challenge 1: GPU starvation due to Host Copy.}
Enforcing exclusive PCIe access naively introduces severe head-of-line blocking because serving flows differ sharply in both urgency and duration. As \Cref{fig:motiv_prio}(a) shows, D2D collectives exhibit virtually zero temporal slack because subsequent layer kernels block immediately on collective outputs along the generation critical path. In contrast, prefetched H2D copies tolerate wide slack windows spanning tens to hundreds of milliseconds before consumption. Expert reloading also supports advance prefetching, ensuring that reloaded experts are only required once execution reaches their corresponding layer. At the same time, \Cref{fig:motiv_prio}(b) shows that a full H2D KV reload ($133$\,ms on average) exceeds the mean inter-collective compute gap ($1.9$\,ms) by 70$\times$.
Allowing the monolithic host copy to hold the link exclusively therefore stalls dozens of consecutive critical-path collectives. Because PCIe DMA engines cannot preempt an in-flight copy descriptor, \emph{Priority-Aware Preemptible Scheduling} classifies zero-slack synchronous D2D collectives as high-priority (\emph{real-time}) tasks and slack-tolerant H2D/D2H copies or asynchronous D2D weight migrations as low-priority (\emph{best-effort}) tasks, partitioning best-effort transfers into adaptive \emph{chunks} sized to inter-collective gaps. This allows real-time collectives to preempt background traffic at chunk boundaries.

\begin{figure}[t]
    \centering
    \begin{minipage}[c]{0.3\linewidth}
        \centering
        \includegraphics[width=\linewidth]{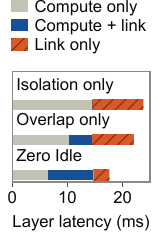}
        \caption{MoE latency breakdown of each layer. }
        \label{fig:motiv-pipe}
    \end{minipage}
    \hfill
    \begin{minipage}[c]{0.66\linewidth}
        \centering
        \small
        \captionof{table}{PCIe scheduling capabilities across LLM systems ($\circ$ denotes coarse-window deferral or partial one-way overlap). 
        }
        \label{tab:space}
        \setlength{\tabcolsep}{1pt}
        \begin{tabular}{@{}>{\raggedright\arraybackslash}p{60pt}ccc@{}}
        \toprule
        System & \makecell{PCIe \\ Time- \\ Sharing} & \makecell{Priority- \\ Aware \\ Preemptible} & \makecell{Zero- \\ Idle \\ Pipelining} \\
        \midrule
        NCCL & $\times$ & $\times$ & $\times$ \\
        FluxMoE~\cite{liu2026fluxmoedecouplingexpertresidency} & $\times$ & $\times$ & $\circ$ \\
        Strata~\cite{Strata} & $\times$ & $\times$ & $\circ$ \\
        VarioPath~\cite{fei2026variopathworkloadawarealltoallcommunication} & $\checkmark$ & $\times$ & $\times$ \\
        ThunderEP~\cite{lee2026efficientexpertparallelcommunicationpcieconnected} & $\times$ & $\times$ & $\circ$ \\
        \textbf{\name{}} & $\checkmark$ & $\checkmark$ & $\checkmark$ \\
        \bottomrule
        \end{tabular}
    \end{minipage}
\end{figure}

\textbf{Challenge 2: Idle PCIe link.}
Even with conflict-free rounds and priority preemption, executing communication rounds and GPU kernels across coarse stage barriers leaves either PCIe ports or GPU SMs idle. 
\Cref{fig:motiv-pipe} breaks down per-layer MoE latency into pure computation (\emph{Compute only}), overlapped execution (\emph{Compute + link}), and exposed communications (\emph{Link only}). Running conflict-free rounds and expert kernels sequentially (\emph{Isolation-only}) removes contention yet achieves zero overlap, leaving a large exposed communication. Overlapping only the return combine phase (\emph{Overlap-only}) hides part of the outbound transfer yet leaves dispatch stage contention and unoverlapped. \emph{Zero-Idle PCIe Pipelining} instead coordinates transfers as chunk-level producers and GPU kernels as consumers: independent per-source completion triggers expert computation as soon as the first dispatch round lands, finished outputs immediately enqueue outbound combine rounds, and ready best-effort chunks fill remaining free-port intervals, expanding \emph{Compute + link} overlap.

\Cref{tab:space} compares \name{} with prior systems. Streaming offloaders (FluxMoE~\cite{liu2026fluxmoedecouplingexpertresidency}, Strata~\cite{Strata}) and host-staged exchanges (ThunderEP~\cite{lee2026efficientexpertparallelcommunicationpcieconnected}) overlap transfers with computation yet leave shared PCIe paths uncoordinated, incurring contention collapse. Round-based schedulers (VarioPath~\cite{fei2026variopathworkloadawarealltoallcommunication}) serialize A2A collectives without cross-flow preemption or compute pipelining. \name{} unifies all three capabilities around the chunk primitive.

\subsection{System Overview}
\label{sec:idea:overview}

\begin{figure}[t]
\centering
\includegraphics[width=\linewidth]{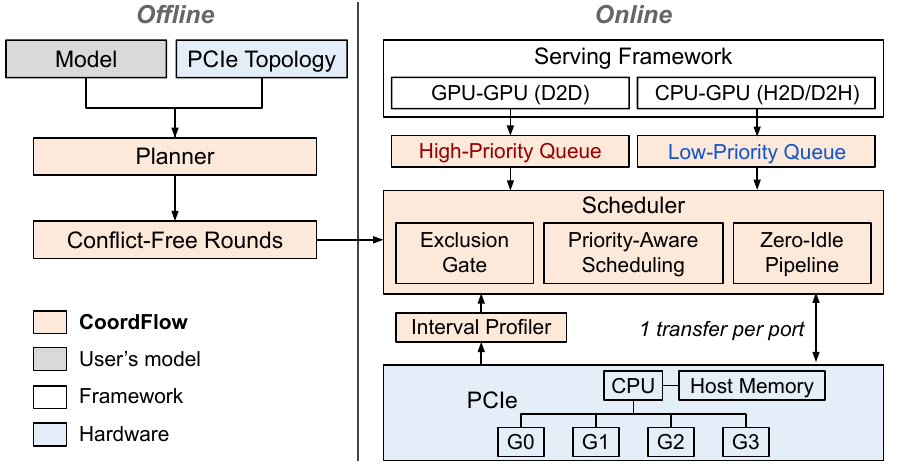}
\caption{Architecture of \name{}, combining an offline topology-aware round planner with an online chunk-level PCIe scheduler.
}
\label{fig:overview}
\end{figure}

\Cref{fig:overview} illustrates the architecture of \name{}: an \emph{offline stage} that constructs conflict-free round plans from the model structure and PCIe topology, and an \emph{online stage} that arbitrates chunk-level scheduling across real-time and best-effort flows during generation.

During the \emph{offline stage}, the planner profiles directional pair bandwidths across the server's \texttt{PIX}, \texttt{PXB}, or \texttt{NODE} topology and synthesizes conflict-free round templates for multi-peer D2D collectives so that every GPU port serves at most one transfer per round. For static communication patterns, these planned flows remain fixed at runtime. However, when dynamic MoE routing or expert migration produces skewed runtime traffic matrices, the planner instantiates per-round byte allocations online from the pre-profiled topology model.

During the \emph{online stage}, incoming transfers enter per-GPU \emph{high-priority} (\emph{real-time} synchronous D2D collectives) and \emph{low-priority} (\emph{best-effort} H2D/D2H copies and background D2D migrations) queues governed by three mechanisms. \emph{PCIe Time-Sharing} executes conflict-free D2D rounds while an \emph{exclusion gate} blocks queued host chunks during active collectives. \emph{Priority-Aware Preemptible Scheduling} pairs an online \emph{interval profiler} with adaptive chunking and fitness checking to fit best-effort chunks into measured inter-collective gaps under consumer deadlines. \emph{Zero-Idle PCIe Pipelining} overlaps round-level D2D transfers with GPU kernel execution and issues ready best-effort chunks whenever ports become free.

%% file: sec/4_design.tex
\section{\name{} Design}
\label{sec:design}

\begin{figure}[t]
    \centering
    \includegraphics[width=\linewidth]{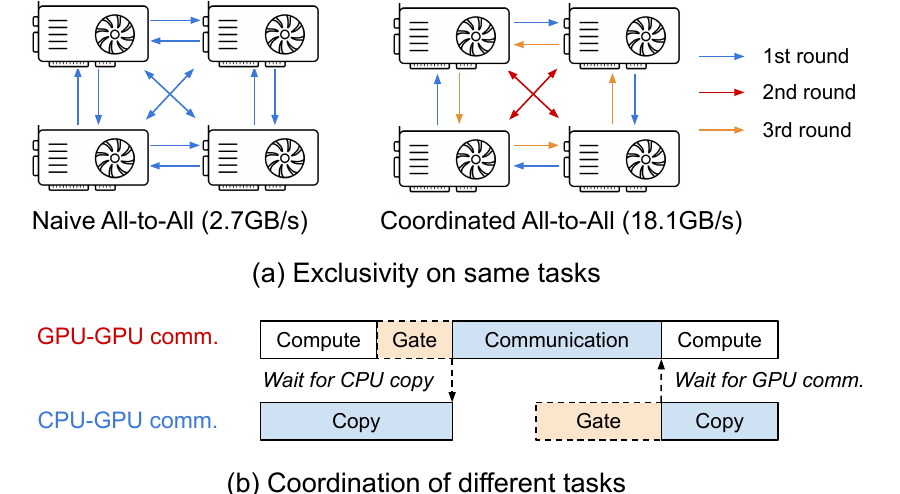}
    \caption{PCIe Time-Sharing across intra-collective and cross-flow traffic. (a) Decomposing concurrent A2A into conflict-free P2P rounds; (b) Coordinating D2D collectives and host--device copies via a link exclusion gate.
    }
    \label{fig:exclusive}
\end{figure}

\subsection{Coordinated PCIe Time-Sharing}
\label{sec:design:abs}

As characterized in \Cref{sec:motiv:a2a,sec:motiv:mix}, contention collapse in LLM serving arises from two concurrent access patterns: (1) multi-peer D2D fan-in and fan-out within a collective (\Cref{tk:sources}), and (2) simultaneous D2D collectives and host--device copies colliding on the same GPU link (\Cref{tk:hostpeer}). Enforcing exclusive PCIe Time-Sharing requires eliminating both intra-collective port sharing and cross-flow link collisions.

\subsubsection{Conflict-Free All-to-All Decomposition}
\label{sec:design:rounds}

We model a $G$-GPU interconnect as a set of directional \emph{ports}: each GPU $g$ exposes an outbound port $\mathit{out}(g)$ and an inbound port $\mathit{in}(g)$ representing the two directions of its PCIe link. Offline topology profiling assigns a standalone \emph{pair rate} $b(s,d)$ to each ordered GPU pair $(s,d)$, capturing the uncontended transfer bandwidth from $\mathit{out}(s)$ to $\mathit{in}(d)$ across the underlying \texttt{PIX}, \texttt{PXB}, or \texttt{NODE} path. Because posted D2D writes travel unidirectionally from $\mathit{out}(s)$ to $\mathit{in}(d)$ (\Cref{sec:back:pcie}), two D2D transfers are conflict-free whenever they have distinct senders and distinct receivers.

\begin{figure}[t]
\centering
\includegraphics[width=\linewidth]{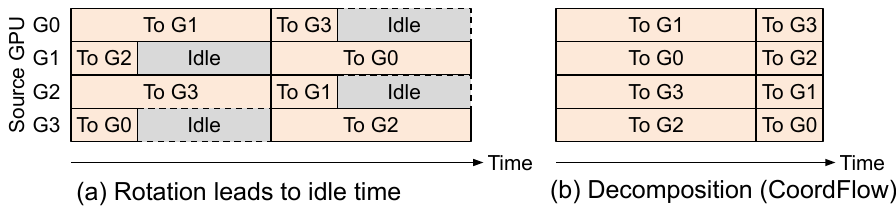}
\caption{Scheduling skewed traffic across four GPUs: (a) fixed rotation pairs unequal transfers and introduces port idle bubbles; (b) chunk-level BvN decomposition removes idle padding.}
\label{fig:rounds}
\end{figure}

A collective communication operation forms a $G \times G$ byte traffic matrix $M$, where $M[s,d]$ denotes the bytes GPU $s$ sends to GPU $d$. Issuing all off-diagonal entries concurrently (\Cref{fig:exclusive}(a), left) forces each port to multiplex up to $G-1$ peers and induces the throughput collapse shown in \Cref{sec:motiv:a2a}. To eliminate contention, the scheduler decomposes $M$ into a sequence of conflict-free \emph{rounds} (\Cref{fig:exclusive}(a), right). Each round $R$ forms a bipartite matching between outbound and inbound ports so no two transfers in $R$ share a port. Transferring each matched entry $(s,d) \in R$ in full yields round duration
\[
T(R) = \max_{(s,d)\in R} M[s,d]/b(s,d),
\]
and the scheduling objective is to cover $M$ with rounds that minimize total duration $\sum_R T(R)$ (\Cref{fig:rounds}).

\paragraph{Round-Level Separation and Optimality Bound.}
Under single-transfer-per-port service at pair rate $b(s,d)$, entry $(s,d)$ occupies $\mathit{out}(s)$ and $\mathit{in}(d)$ for \updated{transfer time} $A[s,d] = M[s,d]/b(s,d)$. Defining the \emph{load} of port $p$ as the sum of $A$ over all entries incident to $p$, no conflict-free schedule can complete earlier than $L = \max(\max_s \sum_d$ $A[s,d],\, \max_d \sum_s A[s,d])$, the load of the busiest port. When every pair operates at the link rate, $L$ also bounds concurrent schedules, while \Cref{sec:motiv:a2a} shows that concurrency further reduces aggregate bandwidth below that cap. Any sequence of rounds in which a busiest port never idles achieves the lower bound $L$ while eliminating port sharing by construction.

For a uniform traffic matrix with equal pair rates, the cyclic \emph{rotation} schedule $R_k = \{(i, (i+k) \bmod G)\}$ for $k = 1,\dots,G-1$ achieves $L$ with zero idle slack, as each round pairs equal-sized transfers in a permutation.

\paragraph{Skew-Aware Chunk Decomposition.}
Fixed rotation degrades when dynamic token routing skews $M$. Because round $k$ statically pairs GPU $i$ with GPU $(i+k)\bmod G$ regardless of volume, skewed expert popularity places heavy entries alongside light entries within the same round (\eg \updated{the imbalance} in \Cref{fig:rounds}(a)). Ports assigned shorter transfers finish early and sit idle until the round's bottleneck entry $\max_i A[i, (i+k)\bmod G]$ finishes, inflating total collective time to $\sum_k \max_i A[i, (i+k)\bmod G] > L$.
Eliminating intra-round idle bubbles therefore requires selecting each round's matching from the residual load on each port and splitting long transfers across rounds at \emph{chunk} boundaries.

For arbitrary traffic matrices and heterogeneous pair rates, the planner applies a \updated{chunk-level} BvN decomposition \updated{(\Cref{alg:rounds})}. \updated{Each off-diagonal entry's transfer time $A[s,d]$ divides into chunks of at most $q$, giving} $Q[s,d] = \lceil M[s,d] / (q \cdot b(s,d)) \rceil$ \updated{chunks}, and dummy idle entries pad $Q$ so every row and column sums to the busiest port's \updated{load in chunks,} $L_q$. The decomposition repeatedly extracts a perfect matching $P$ on $\{Q > 0\}$ that maximizes the bottleneck allocation $t = \min_{(s,d)\in P} Q[s,d]$, emits a round transferring $t \cdot q \cdot b(s,d)$ bytes (clamped to remaining payload bytes) on each non-idle pair, and subtracts $t$ from $P$. Transfers exceeding a single round's allocation split cleanly at chunk boundaries and resume in subsequent rounds, terminating in $O(G^2)$ rounds within \updated{at most $q$} per entry of the lower bound $L$. \updated{As \Cref{fig:rounds}(b) illustrates, we eliminate the idle time in \Cref{fig:rounds}(a) by placing transfers of similar size in the same round.}

\begin{algorithm}[t]
\caption{Conflict-free rounds for a traffic matrix}
\label{alg:rounds}
\begin{algorithmic}[1]
\Require traffic matrix $M$ ($G \times G$ bytes), pair rates $b$, \updated{per-chunk transfer time $q$}
\Ensure rounds $R_1, R_2, \dots$, each a matching of ports
\State $Q[s,d] \gets \lceil M[s,d] / (q \cdot b(s,d)) \rceil$ for $s \ne d$ \Comment{\updated{chunks}}
\State $L_q \gets \max(\max_s \sum_d Q[s,d],\ \max_d \sum_s Q[s,d])$ \Comment{busiest port}
\State pad $Q$ with idle entries so every row and column sums to $L_q$ \Comment{diagonal first}
\While{$Q \ne 0$}
  \State $P \gets$ perfect matching on $\{Q > 0\}$ maximizing $\min_{(s,d)\in P} Q[s,d]$ \Comment{bottleneck matching}
  \State $t \gets \min_{(s,d)\in P} Q[s,d]$
  \State emit round $P$: $t \cdot q \cdot b(s,d)$ bytes on each non-idle $(s,d) \in P$
  \State $Q[s,d] \gets Q[s,d] - t$ for $(s,d) \in P$
\EndWhile
\end{algorithmic}
\end{algorithm}

\subsubsection{Cross-Flow Host--Device Coordination}
\label{sec:design:excl}
\updated{Round plans} cannot coordinate H2D and D2H offloading copies, which arrive asynchronously on returning user sessions or dynamic weight prefetches. Because \updated{H2D reads issue read requests outbound while receiving data inbound} (\Cref{sec:back:pcie}), concurrent outbound D2D transfers collapse H2D throughput, while D2H writes starve concurrent D2D rings (\Cref{sec:motiv:mix}). Coordinating mixed flows therefore requires \updated{exclusive access to} both ports of a GPU's link via an online \emph{exclusion gate} (\Cref{fig:exclusive}(b)). Before a D2D collective begins on a GPU, it waits for any in-flight host chunk on that link to finish. Conversely, while the GPU participates in a D2D collective, the gate holds back queued H2D and D2H chunks until the collective completes. Expressing these exclusion constraints as device-queued event dependencies enforces isolation without host-side polling on the data path. 

\subsection{Preemptible and Zero-Idle Scheduling}
\label{sec:design:gaps}

While PCIe Time-Sharing eliminates contention collapse, enforcing exclusive link access introduces two system-level challenges that can negate raw bandwidth gains: (1)~\emph{head-of-line blocking}, when long, non-urgent host copies delay critical-path D2D collectives, and (2)~\emph{link and compute idling}, when sequential transfer rounds and kernel stages wait at coarse synchronization barriers. \name{} resolves these two challenges through Priority-Aware Preemptible Scheduling and Zero-Idle PCIe Pipelining.

\begin{figure}[t]
\centering
\includegraphics[width=\linewidth]{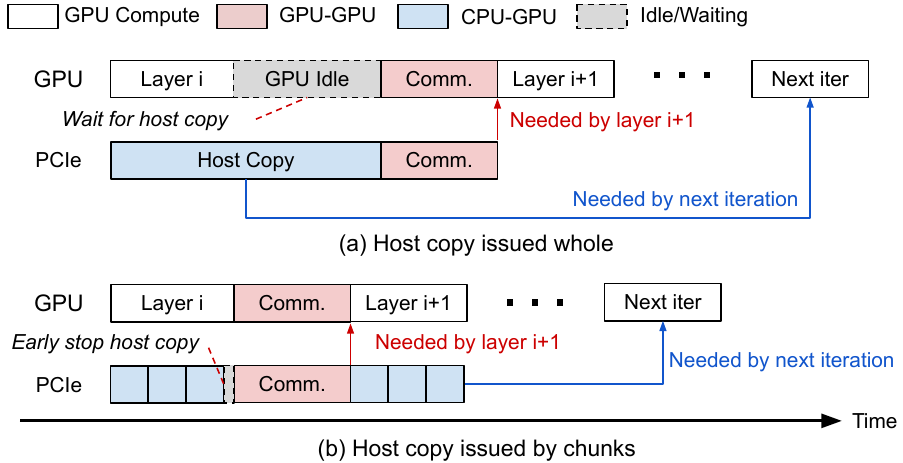}
\caption{Comparison between naive and priority-aware exclusive execution: (a) monolithic host copies block critical-path D2D collectives; (b) chunked host copies yield the link at inter-collective boundaries.}
\label{fig:chunk-timeline}
\end{figure}

\subsubsection{Priority-Aware Preemptible Scheduling}
Naive exclusive access stalls critical-path execution behind background transfers needed only by future layers or iterations. As shown in \Cref{fig:chunk-timeline}(a), distributed forward passes issue D2D collectives between consecutive layers, whereas an arriving H2D copy (\eg reloading a session's KV cache) or background D2D weight migration can span many layer intervals. Waiting for the entire background transfer to finish stalls collectives, even yielding higher end-to-end latency than uncoordinated concurrent execution.

\begin{figure}[t]
\centering
\includegraphics[width=\linewidth]{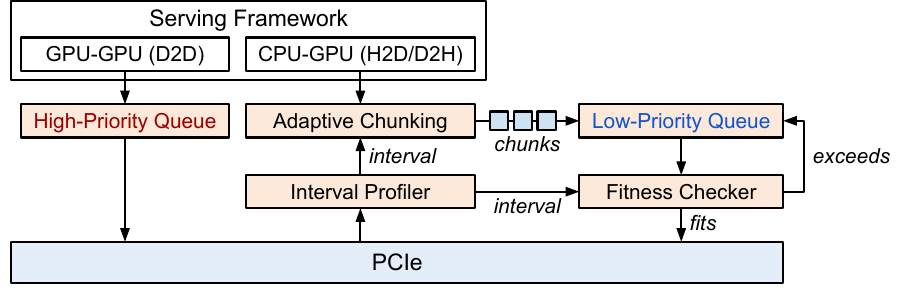}
\caption{Workflow of priority-aware preemptible scheduling.}
\label{fig:scheduler}
\end{figure}

\updated{\Cref{fig:scheduler} describes the scheduler's workflow: high-priority tasks go straight to the link, while low-priority tasks pass through adaptive chunking and a fitness checker, both guided by the interval profiler.}
To \updated{mitigate} critical-path stalls, the scheduler assigns priorities according to temporal slack (\Cref{fig:motiv_prio}(a)). Synchronous D2D collectives receive \emph{high priority} (\emph{real-time} class) because they carry newly computed activations that immediately block the next layer's kernels. In contrast, H2D weight prefetches (initiated several layers ahead), KV-cache reloads (initiated ahead of session admission), background D2H evictions, and asynchronous D2D weight migrations receive \emph{low priority} (\emph{best-effort} class), yielding the link whenever a real-time collective becomes ready.

Because PCIe DMA engines cannot preempt an in-flight copy descriptor mid-transfer \cite{STGM,GPUSync,RGEM}, we separate low-priority tasks into multiple chunks and preempt at chunk boundaries. An online \emph{interval profiler} monitors the compute interval between consecutive real-time D2D collectives, guiding \emph{adaptive chunking} to partition each low-priority task into chunks fitted to those intervals. Chunk sizing balances a core architectural trade-off: oversized chunks overrun the compute interval and delay the next real-time collective, whereas tiny chunks incur repeated DMA launch overhead.

At each scheduling point, if the high-priority queue is non-empty, the scheduler issues the next real-time D2D task immediately after any single in-flight chunk finishes, bounding preemption delay to at most one chunk. When the high-priority queue is empty, a \emph{fitness checker} compares the next low-priority chunk against the remaining profiled interval before the upcoming D2D collective. Fitting chunks issue immediately, whereas chunks exceeding the remaining window terminate early or defer until after the collective (as shown in \Cref{fig:chunk-timeline}(b)), \updated{mitigating critical-path stalls}.

\textbf{Bounding Starvation via Consumer Deadlines.}
Deferring low-priority chunks indefinitely under sustained collective traffic would delay prefetched weights or KV caches past the point where GPU kernels consume them. Every best-effort task therefore carries a \emph{consumer deadline} measured in remaining inter-collective intervals before its consuming layer or iteration executes. Low-priority tasks execute in earliest-deadline-first (EDF) order with a minimum per-interval chunk floor equal to remaining bytes divided by remaining intervals\updated{, which overrides the fitness checker when slack runs short. Any chunks remaining at the deadline} convert to real-time tasks and promote ahead of the consuming kernel to guarantee forward progress.

\subsubsection{Zero-Idle PCIe Pipelining}
\label{sec:design:pipe}
\begin{figure}[t]
\centering
\includegraphics[width=\linewidth]{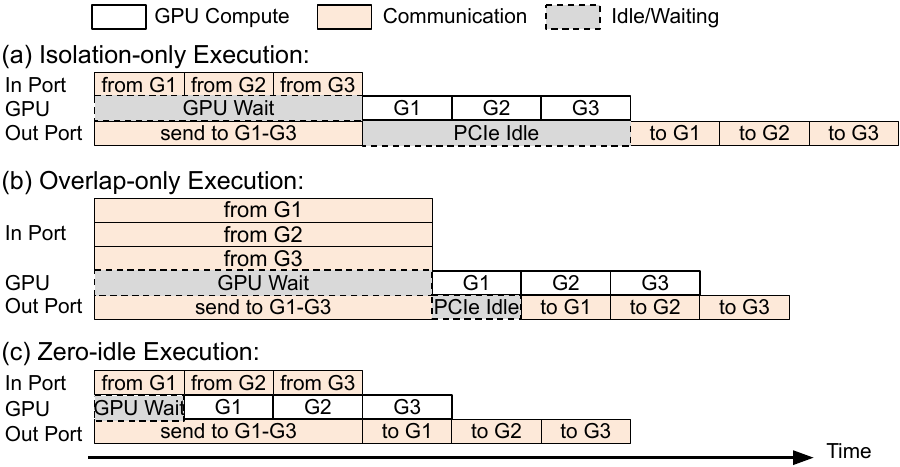}
\caption{Comparison of communication--computation schedules: (a) Isolation-only executes conflict-free rounds and computation sequentially, (b) Overlap-only overlaps computation with return transfers only, leaving the concurrent dispatch unoverlapped, and (c) Zero-Idle PCIe Pipelining overlaps computation with both dispatch and return rounds.}
\label{fig:early-load}
\end{figure}

Conflict-free rounds (\Cref{sec:design:rounds}) and priority chunking still leave PCIe links underutilized if transfers and computation execute across coarse stage barriers (\Cref{fig:early-load}). Under \emph{Isolation-only} execution (\Cref{fig:early-load}(a)), forward and backward collective rounds run only before and after all expert computations complete across all tokens, while reactive offloaders wait until layer boundaries to issue host copies, leaving PCIe ports idle throughout active computation. Prior tile-pipelined designs~\cite{lee2026efficientexpertparallelcommunicationpcieconnected} follow an \emph{Overlap-only} pattern (\Cref{fig:early-load}(b)) that overlaps only the secondary return transfer with computation: initial token dispatch still broadcasts concurrently across all peers, incurring contention collapse and stalling GPU SMs until the entire dispatch completes.

\emph{Zero-Idle PCIe Pipelining} eliminates both stalls by coupling conflict-free round scheduling with fine-grained producer--consumer execution (\Cref{fig:early-load}(c)). Partitioning dispatch into sequential conflict-free rounds on dedicated copy engines (\Cref{sec:design:rounds}) delivers one peer's token chunk per round without consuming SM resources, allowing SMs to process round~1's data concurrently while the inbound port receives round~2. As soon as computation finishes for a given round, the scheduler queues the resulting output chunk for return transmission; once outbound ports finish the initial dispatch phase (preserving directional port exclusivity), return rounds stream out concurrently alongside trailing computations. Across any remaining intervals where ports sit free of real-time collectives, the scheduler immediately issues ready best-effort chunks, eliminating avoidable idling across both PCIe ports and GPU SMs.

%% file: sec/5_impl.tex
\section{Implementation}
\label{sec:impl}

We implement \name{} on PyTorch in 4.1k lines of Python and C++/CUDA extension code, attaching to vLLM~0.23~\cite{vllm} and SGLang 0.5.18~\cite{zheng2024sglangefficientexecutionstructured} through \linesVllmK{}k and \linesSglangK{}k lines of import-time interposition hooks without forking either framework.

\textbf{Copy-Engine Transport and Stream Signaling.}
\label{sec:impl:core}
Collective libraries such as NCCL~\cite{nccl} execute peer transfers using SM-resident kernels that compete with model computation for SMs during overlap. In contrast, \name{} executes decomposed D2D rounds via asynchronous DMA peer copies over CUDA Inter-Process Communication (IPC) buffers on dedicated GPU copy engines, consuming zero SMs. Host--device chunks also execute on GPU copy engines: each paged KV chunk coalesces scattered host pages into a single \texttt{cudaMemcpyBatchAsync} submission. Copy streams signal per-source round completion for Zero-Idle PCIe Pipelining (\Cref{sec:design:pipe}) by writing monotonic 64-bit counters in pinned host memory via stream memory operations. Wrapped collectives record CUDA events from which the interval profiler tracks inter-collective compute intervals (\Cref{sec:design:gaps}), and both the exclusion gate (\Cref{sec:design:excl}) and chunk ordering use stream-to-stream event dependencies with no host thread waiting on the data path.


\textbf{Serving Framework Integration.}
\label{sec:impl:frameworks}
Both adapters preserve each framework's native attention backends, general matrix multiplication (GEMM) kernels, and NCCL TP All-Reduce collectives (interposed with exclusion-gate and interval-profiler events), while retaining existing data-placement policies.

\textbf{CUDA-Graph Execution Handling.}
\label{sec:impl:graphs}
Both vLLM and SGLang capture decode passes and small batches into CUDA graphs. Because a graph replay submits its internal kernels and collectives atomically without returning control to the host runtime, internal inter-collective intervals remain opaque during replay. 
Therefore, \name{} schedules adaptive chunks around eager passes and coordinates graph replays according to collective volume. 

%% file: sec/6_eval.tex
\section{Evaluation}
\label{sec:eval}

\subsection{Experimental Setup}
\label{sec:eval:setup}

\paragraph{Hardware Platforms.}
We evaluate \name{} across three four-GPU PCIe~4.0 servers spanning two interconnect topologies (\Cref{sec:back:pcie}): (1)~a \texttt{NODE} server with four NVIDIA RTX~6000~Ada GPUs (48\,GB memory each) connected to dedicated root ports of an AMD EPYC~7453 CPU; (2)~a \texttt{NODE} server with four NVIDIA A100 GPUs (40\,GB each, NVLink disabled) on an AMD EPYC~7642 CPU; and (3)~a hybrid \texttt{PIX}/\texttt{PXB} server with four NVIDIA A100 GPUs (40\,GB each) on an Intel Xeon Gold~6326 CPU. 
\updated{PCIe topologies of the \texttt{NODE} servers and the \texttt{PIX}/\texttt{PXB} server are described in \Cref{fig:pcie-flows}(c) and \Cref{fig:pcie-flows-pix+pxb}, respectively. }

\paragraph{Workloads and Baselines.}
We evaluate four LLM serving scenarios spanning two regimes: cross-flow contention between D2D collectives and host--device copies (\emph{Expert Offloading} and \emph{KV-Cache Offloading}), and inter-GPU contention across D2D transfers (\emph{EPLB} and \emph{DP+EP MoE Exchange}). 
Each workload compares \name{} against both the underlying serving framework and specialized prior systems under identical memory budgets and parallelism degrees: (a)~\textbf{Expert Offloading} serves Qwen3-30B-A3B ($12.5\%$ of experts in host DRAM) against vLLM's layer-prefetch offloader 
and FluxMoE~\cite{liu2026fluxmoedecouplingexpertresidency}; (b)~\textbf{KV-Cache Offloading} serves dense Qwen3-32B under 4-way TP against SGLang and Strata~\cite{Strata}; (c)~\textbf{EPLB} serves Qwen3-30B-A3B with expert rebalancing triggered every $1500$ steps against vLLM; 
and (d)~\textbf{DP+EP MoE Exchange} evaluates 4-way DP+EP prefill latency on 24-request batches across prompt lengths on Qwen3-30B-A3B against vLLM, ThunderEP~\cite{lee2026efficientexpertparallelcommunicationpcieconnected}, and VarioPath~\cite{fei2026variopathworkloadawarealltoallcommunication}. We select SGLang for KV cache offloading because only Strata is built on SGLang. 
Online serving workloads replay long-context requests from LooGLE \cite{li-etal-2024-loogle} and LongBench \cite{bai2024longbench2,bai2024longbench} across increasing arrival rates. We use two metrics, Time to First Token (TTFT) \cite{Strata,CachedAttention,liu2026fluxmoedecouplingexpertresidency} and Time Between Tokens (TBT) \cite{muxwise,QoServe,yu2026superinfer,chunked-prefill,patel2024splitwise}, to compare the speedups.

\begin{figure*}[t]
\centering
\includegraphics[width=\linewidth]{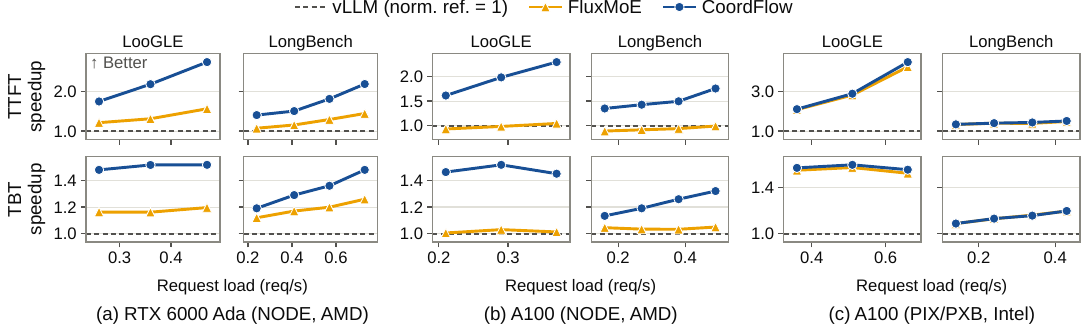}
\caption{Expert Offloading ($12.5\%$ of experts in host memory): mean TTFT and TBT speedup normalized to {vLLM}. } 
\label{fig:e2e-s2}
\end{figure*}

\begin{figure*}[t]
\centering
\includegraphics[width=\linewidth]{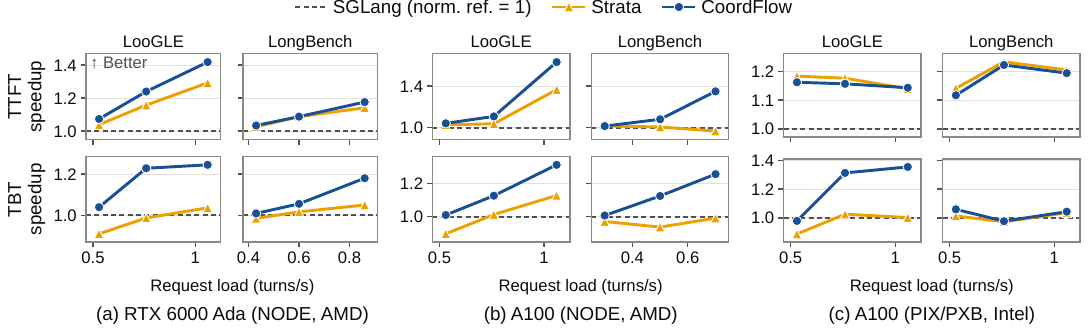}
\caption{KV-Cache Offloading: mean TTFT and TBT speedup normalized to SGLang across returning-session arrival rates.} 
\label{fig:e2e-s3}
\end{figure*}

\subsection{End-to-End Serving Performance}
\label{sec:eval:mixed}

\paragraph{Cross-Flow Contention with Host Copies.}
\Cref{fig:e2e-s2,fig:e2e-s3} report serving performance for {Expert Offloading} and {KV-Cache Offloading} across offered loads. 
On both \texttt{NODE} platforms, \name{} \updated{mostly outperforms the baselines and its speedup grows as request arrival rates increase, especially in TTFT}. 
In Expert Offloading (\Cref{fig:e2e-s2}), on average, \name{} outperforms FluxMoE by $1.52\times$--$2.19\times$ in TTFT and \updated{$1.17\times$--$1.43\times$ in TBT} at high load across the two \texttt{NODE} servers while widening its lead over {vLLM} offloading. Under rising load, FluxMoE's uncoordinated H2D expert streams contend more frequently with TP All-Reduce collectives across \texttt{NODE} host bridges, whereas \name{} isolates both flows and schedules adaptive expert chunks inside inter-collective compute intervals. 
{KV-Cache Offloading} (\Cref{fig:e2e-s3}) exhibits the same load-scaling trend, improving TTFT by \updated{$1.03\times$--$1.39\times$} and \updated{TBT by $1.12\times$--$1.27\times$} over Strata on \texttt{NODE} \updated{at high load; on the RTX~6000~Ada server, gains are} larger on LooGLE than on LongBench because LooGLE's longer document contexts generate heavier H2D reload bursts and wider contention windows that degrades Strata's bandwidth.

\updated{Although the \texttt{PIX}/\texttt{PXB} platform uses the same A100 GPUs as the \texttt{NODE} A100 platform, \name{} performs only on par with FluxMoE there.}
Because \texttt{PIX}/\texttt{PXB} switches route D2D collectives directly between GPUs without crossing CPU host bridges (\Cref{sec:motiv:mix}), concurrent H2D copies \updated{do not degrade the aggregate bandwidth, so FluxMoE's streaming suffers little interference. 
As a result, \name{}'s average improvement over FluxMoE shrinks to $1.02\times$ in TTFT and $1.01\times$ in TBT, while it retains large speedups over {vLLM} offloading: $2.16\times$ in TTFT and $1.33\times$ in TBT on average.}
In {KV-Cache Offloading} on \texttt{PIX}/\texttt{PXB} (\Cref{fig:e2e-s3}), \name{} matches Strata on TBT \updated{on LongBench, while improving it by $1.10\times$--$1.35\times$ on LooGLE by avoiding} Strata's decode degradation caused by heavy KV cache loading. 
Thus, \name{} eliminates cross-flow contention that would otherwise allow host copies to contend for decode bandwidth, achieving an average of $1.17\times$ TTFT and $1.12\times$ TBT improvements over SGLang.

\begin{figure*}[t]
\centering
\includegraphics[width=\linewidth]{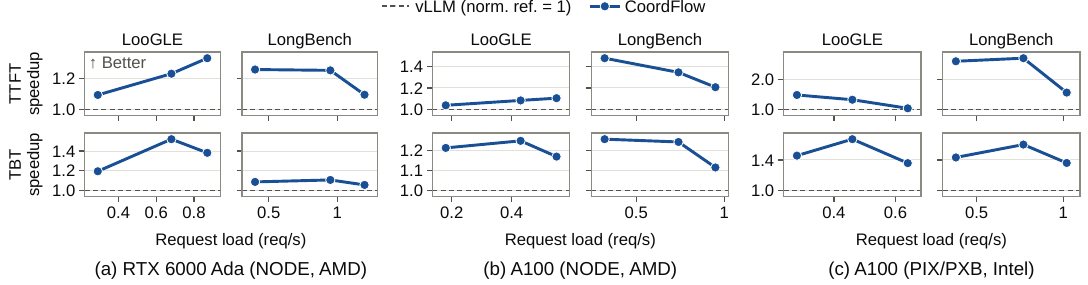}
\caption{EPLB (rebalancing every 1500 steps): mean TTFT and TBT speedup normalized to vLLM.} 
\label{fig:e2e-s4}
\end{figure*}

\begin{figure}[t]
\centering
\includegraphics[width=\linewidth]{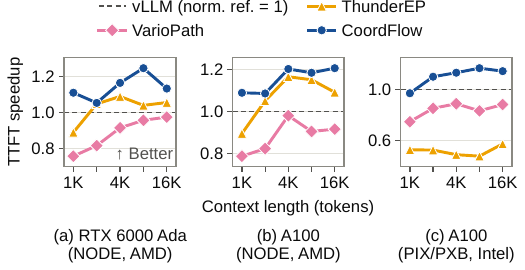}
\caption{DP+EP MoE Exchange: prefill speedup over vLLM.} 
\label{fig:e2e-s5}
\end{figure}

\paragraph{Contention Across Inter-GPU Collectives.}
\Cref{fig:e2e-s4,fig:e2e-s5} evaluate device-only contention in EPLB and DP+EP MoE Exchange. In EPLB (\Cref{fig:e2e-s4}), interleaving conflict-free migration chunks between collectives eliminates vLLM's rebalancing stalls across all three servers. As a result, \name{} reduces average TTFT by $1.21\text{--}1.8\times$ and TBT by $1.21-1.48\times$ compared to vLLM across the three platforms.
In DP+EP MoE Exchange (\Cref{fig:e2e-s5}), \name{} outperforms vLLM, ThunderEP, and VarioPath across prompt lengths and topologies\updated{, except for 1K-token prompts on \texttt{PIX}/\texttt{PXB}, where it matches vLLM}. 
VarioPath eliminates port contention via sequential rounds but enforces inter-round barriers without overlapping expert computation, and therefore it falls below vLLM. 
\updated{ThunderEP overlaps tile-level combine transfers, yet it routes inter-GPU tokens through host DRAM. While independent host bridges absorb this traffic on \texttt{NODE}, the shared host uplink on \texttt{PIX}/\texttt{PXB} splits bandwidth evenly across all GPUs. As a result, each GPU receives only a small fraction of the link capacity, making ThunderEP significantly slower than vLLM.} Conversely, \name{} consistently outperforms vLLM across all three platforms, achieving a $1.11-1.36\times$ speedup.

\subsection{Bandwidth and Runtime Overhead Analysis}
\label{sec:eval:collapse}

\begin{figure}
    \centering
    \includegraphics[width=\linewidth]{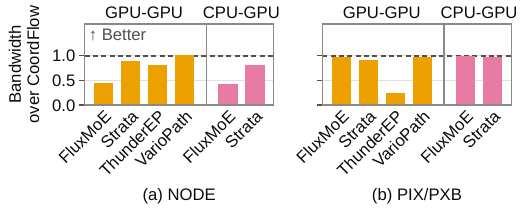}
    \caption{Effective D2D and H2D bandwidth over \name{}.}
    \label{fig:fixed-bw}
\end{figure}


To isolate link-level efficiency from execution overlap, \Cref{fig:fixed-bw} compares effective D2D and H2D transfer bandwidth normalized to \name{}. On the \texttt{NODE} topology, VarioPath matches \name{}'s D2D link rate because all inter-GPU links are homogeneous and yield identical conflict-free round schedules. Therefore, \name{}'s end-to-end speedup over VarioPath in \Cref{fig:e2e-s5} comes directly from Zero-Idle PCIe Pipelining. 
On heterogeneous \texttt{PIX}/\texttt{PXB} links, topology-aware scheduling gives \name{} \updated{slightly higher D2D bandwidth than VarioPath}. ThunderEP sustains moderate D2D bandwidth on \texttt{NODE} via independent CPU root ports, then drops on \texttt{PIX}/\texttt{PXB} where all four GPUs contend for the shared host uplink. Among offloaders on \texttt{NODE}, continuous cross-flow collisions cost FluxMoE over half of both D2D and H2D bandwidth, while Strata loses less bandwidth because shorter KV-reload bursts overlap fewer collectives. 
\updated{On the \texttt{PIX}/\texttt{PXB} platform, both FluxMoE and Strata come within $8\%$ of \name{}'s link rate as D2D transfers are routed through PCIe switches, while H2D bandwidth is limited by the shared host uplink.}

\Cref{tab:overhead} quantifies the overhead of \name{}'s scheduler across three components: \emph{Chunk Submission} (slicing the next chunk from queued transfers and issuing its copies), \emph{Preemption Delay} (the wait time for an arriving real-time collective behind an in-flight chunk, averaged across delayed arrivals), and \emph{Planner} (instantiating routing allocations for upcoming steps). Every component stays below $1$\,ms per event, and together they account for only $1.33\%$ of end-to-end execution time.

\subsection{Ablation Study}
\label{sec:eval:abl}

\begin{figure}[t]
\centering
\includegraphics[width=\linewidth]{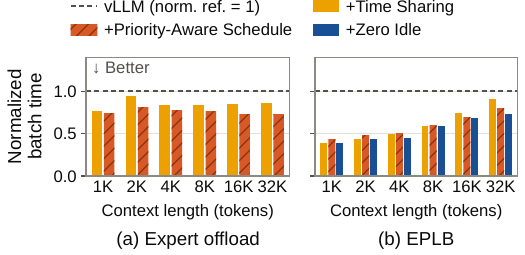}
\caption{Ablation of \name{}'s mechanisms across context lengths on the \texttt{NODE} topology (batch time normalized to vLLM; lower is better).}
\label{fig:abl}
\end{figure}

\Cref{fig:abl} evaluates the incremental contribution of \emph{PCIe Time-Sharing} ({+Time Sharing}), \emph{Priority-Aware Preemptible Scheduling} ({+Priority-Aware Schedule}), and \emph{Zero-Idle PCIe Pipelining} ({+Zero Idle}) on the \texttt{NODE} server using Expert Offloading (host--device contention) and EPLB (inter-GPU contention). 

\begin{table}[t]
    \centering
    \small
    \caption{Runtime scheduling overhead in \name{}.}
    \label{tab:overhead}
    \setlength{\tabcolsep}{4pt}
    \begin{tabular}{@{}lccc@{}}
    \toprule
    Metric & \makecell{Chunk Submission} & \makecell{Preemption delay} & Planner \\
    \midrule
    Latency per call & 435\,$\mu$s & 910\,$\mu$s & 487\,$\mu$s \\
    Fraction & 0.42\% & 0.31\% & 0.60\% \\
    \bottomrule
    \end{tabular}
\end{table}

\textbf{Expert Offloading.} 
In this scheme, intermediate activations require no reverse dispatch--combine exchange, leaving Zero-Idle PCIe Pipelining inactive. 
As shown in \Cref{fig:abl}(a), \textit{PCIe Time-Sharing} prevents slowdowns due to contention between D2D collectives and H2D expert copies, reducing batch latency by $5\%$--$23\%$.
Adding \textit{Priority-Aware Preemptible Scheduling} further reduces latency by $4\%$--$16\%$, confirming that unpreempted host copies stall critical-path collectives even under conflict-free link access. 

\textbf{EPLB.} 
In this scheme, although EPLB involves no host--device transfers, it concurrently executes inter-GPU expert exchange and standard expert parallelism (EP). Therefore, we designate expert exchange as best-effort tasks and standard EP collectives as real-time tasks.
As shown in \Cref{fig:abl}(b), \textit{PCIe Time-Sharing} alone yields substantial gains because contention-mitigated scheduling achieves far higher bandwidth than vLLM's naive A2A communication. However, this benefit diminishes as context length grows, since computation accounts for an increasingly larger share of execution time. Meanwhile, \textit{Priority-Aware} scheduling provides gains for longer contexts, as shorter contexts leave narrow slacks, causing frequent preemption of expert exchanges and introducing preemption and chunk-restart overhead. In contrast, \textit{Zero-Idle} pipelining delivers consistent improvements across all context lengths.

\subsection{Sensitivity Analysis}
\label{sec:eval:sens}

\begin{figure}[t]
\centering
\includegraphics[width=\linewidth]{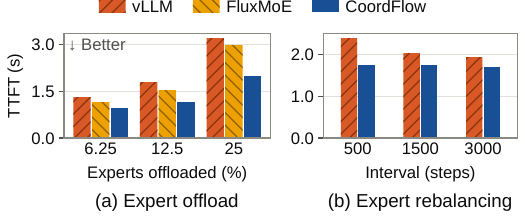}
\caption{Sensitivity study on the \texttt{NODE} topology: (a) mean TTFT across offloaded expert fractions; (b) mean TTFT across EPLB rebalancing intervals.}
\label{fig:sens}
\end{figure}

\Cref{fig:sens} examines how \name{} scales with offloading pressure and migration frequency on the \texttt{NODE} server. First, \Cref{fig:sens}(a) sweeps the fraction of offloaded experts from $6.25\%$ to $25\%$. As a larger share of experts resides in host DRAM, heavier per-layer H2D traffic intensifies collisions with D2D collectives in FluxMoE and lengthens blocking stalls in {vLLM}, causing \name{}'s TTFT advantage to widen steadily with offloading pressure. Second, \Cref{fig:sens}(b) sweeps the EPLB rebalancing interval from $3{,}000$ steps down to $500$ steps. Because vLLM halts request processing during each weight rearrangement, frequent adaptation degrades its TTFT sharply. By migrating expert weights incrementally in conflict-free chunks interleaved between collectives, \name{} maintains a nearly flat TTFT across all intervals, decoupling serving latency from adaptation frequency.

%% file: sec/7_relat.tex
\section{Related Work}
\label{sec:related}

\textbf{MoE Communication Optimization.}
Distributed MoE systems optimize expert-parallel communication along two directions. First, kernel- and pipeline-level frameworks customize A2A primitives or split token batches into tiles to overlap transfers with expert kernels~\cite{tutel,deepep2025,zhang2025comet}. Second, load-balancing frameworks mitigate routing skew by replicating, migrating, or re-laying out experts~\cite{FasterMoE,epic,LAER-MoE,zhang2026taottopologyawareoptimaltransport} or by relaxing balance constraints~\cite{chen2026zeppacceleratingdistributedmoe}. However, these systems target NVLink or RDMA fabrics and assume additive link bandwidth under concurrency. On \texttt{NODE} PCIe servers, concurrent multi-peer A2A streams collapse aggregate bandwidth, while uncoordinated migrations stall foreground collectives. \name{} schedules A2A transfers in conflict-free DMA rounds with pipelined computation and interleaves migrations as preemptible chunks.

\textbf{Memory Offloading for Large Models.}
Offloading systems store weights, activations, or KV caches in host DRAM across three categories. Coarse-grained block offloaders swap full layers or tensor blocks across host memory and storage, stalling execution when transfers exceed compute windows~\cite{ZeRO-infinity,FlexGen}. Streaming offloaders such as FluxMoE~\cite{liu2026fluxmoedecouplingexpertresidency} and Strata~\cite{Strata} prefetch cold experts~\cite{finemoe,patterns_behind_chaos} or cached KV contexts~\cite{CachedAttention,CacheBlend} asynchronously on separate streams to overlap with computation. 
Communication-aware prefetchers such as ChunkFlow~\cite{meng2026chunkflowcommunicationawarechunkedprefetching} coordinate layer-wise weight prefetching with collectives by pausing transfers at chunk boundaries. However, ChunkFlow's fixed chunk size does not adapt to changing communication windows, and its layer-wise design does not address bursty KV reloads, dynamic expert migrations, or contention within collectives. \name{} enforces online cross-flow exclusion gating and fits adaptive, deadline-bounded chunks into profiled intervals.

\textbf{PCIe Connection Optimization.}
Recent studies optimize PCIe communication through three approaches. Traffic-reduction systems cut PCIe volume via CPU--GPU hybrid execution~\cite{PowerInfer}, sparse sequence-parallel pruning~\cite{sun2026sparspexploitingcommunicationsparsity}, or contention-aware stage and instance placement~\cite{Mobius,ecoserve}. Collective-reshaping systems relay transfers through host DRAM with prioritized flushes~\cite{Frugal} or tile pipelining as in ThunderEP~\cite{lee2026efficientexpertparallelcommunicationpcieconnected}, or schedule A2A traffic in barrier synchronized conflict-free rounds as in VarioPath~\cite{fei2026variopathworkloadawarealltoallcommunication}. GPU-multiplexing and real-time runtimes swap task states across PCIe~\cite{Nixie} or split single-GPU DMA copies into preemptible chunks~\cite{RGEM,GPUSync,STGM}. However, static placement cannot avoid runtime link sharing under all-GPU collectives and dynamic offloading, while single-GPU chunkers coordinate no multi-GPU collectives. Host-relayed collectives bottleneck shared switch uplinks on \texttt{PIX}/\texttt{PXB}, and barrier synchronized rounds idle links during computation. \name{} manages shared PCIe links via chunk-granular time-sharing, unifying conflict-free rounds, priority preemption, and zero-idle pipelining.

%% file: sec/8_con.tex
\section{Conclusion}
\label{sec:conclusion}
\label{sec:disc}
Existing LLM serving stacks treat the PCIe interconnect as an uncoordinated, statistically multiplexed pipe. We observe that such a design triggers severe contention collapse when multi-peer D2D collectives and asynchronous H2D/D2H offloads share GPU link paths. Based on this observation, we show that serving systems should instead manage PCIe links as time-shared, exclusively allocated resources. Guided by this abstraction, \name{} integrates conflict-free BvN round decomposition and cross-flow exclusion gating (\emph{PCIe Time-Sharing}), interval-profiled chunk preemption  (\emph{Priority-Aware Preemptible Scheduling}), and per-round DMA producer-consumer overlap (\emph{Zero-Idle PCIe Pipelining}). Evaluations across three four-GPU PCIe~4.0 servers spanning \texttt{NODE} and \texttt{PIX}/\texttt{PXB} topologies and four LLM workloads demonstrate \name{} consistently achieves $1.11-2.16\times$ and $1.12-1.48\times$ speedup over vLLM and SGLang on TTFT and TBT, respectively.

